\documentclass[twocolumn]{aastex701}
\begin{document}

\title{Pulsational Stability of Red Supergiants: \\ Metallicity Dependence, New Stability Thresholds, and Implications for Supernova Progenitors}
\author[0009-0002-3866-9562]{Shota Wajima}
\affiliation{Department of Astronomy, Kyoto University, Kitashirakawa-Oiwake-cho, Sakyo-ku, Kyoto, 606-8502, Japan}
\email[show]{wajima@kusastro.kyoto-u.ac.jp}  

\author[0000-0003-2611-7269]{Keiichi Maeda}
\affiliation{Department of Astronomy, Kyoto University, Kitashirakawa-Oiwake-cho, Sakyo-ku, Kyoto, 606-8502, Japan}
\email{keiichi.maeda@kusastro.kyoto-u.ac.jp}

\begin{abstract}
Red supergiants (RSGs) with a large luminosity-mass ratio ($L/M$) may experience a runaway growth of pulsations driven by the $\kappa$ mechanism. The pulsation may introduce an enhanced mass loss, potentially leading to dense and confined circumstellar matter (CSM) frequently found for type II supernova (SN II) progenitors, as well as offering a possible solution for the absence of high-mass SN IIP progenitors (`RSG problem').
In this paper, we investigate the pulsation properties of RSGs under various metallicities, by 
using MESA (Modules for Experiments in Stellar Astrophysics) in the hydrodynamic mode with short time steps to resolve the dynamical timescale, starting at the middle of carbon burning. 
We find that pulsation less likely to evolve to a runaway growth mode in the lower-metallicity environments, and that all the stars in our calculations (with the ZAMS masses of $14-22M_\odot$) are stable against pulsation at $Z=0.1 Z_\odot$. 
Our results offer several observational tests with ongoing and future facilities like Rubin/LSST, Roman, and JWST; the RSG problem may not exist or may have different properties in low-metallicity environments; SNe IIP and IIn at low metallicity and/or high redshift may have different characteristics in view of the associated CSM properties. 
Furthermore, we demonstrate that the core-total mass ratio and the ratio of the Kelvin-Helmholtz timescale to the dynamic timescale serve as more accurate thresholds for pulsation stability in different metallicities than $L/M$, providing a generalized framework applicable to not only RSGs, but also various systems.
\end{abstract}

\keywords{
\uat{Massive stars}{732} --- \uat{Stellar pulsations}{1625} --- \uat{Stellar evolution}{1599} --- \uat{Red supergiant stars}{1375}
}

\section{Introduction}
According to the standard stellar evolution theory, 
most massive stars with ZAMS mass $>8M_\odot$ end their lives by undergoing core collapse supernova (CCSN) explosions. It has been predicted that a large fraction of CCSN progenitors are red supergiants (RSGs) 
\citep[e.g.,][]{2002RvMP...74.1015W}, as confirmed by a large proportion of Type IIP supernovae (SNe IIP) with RSG progenitors among CCSNe. However, the so-called RSG problem casts doubt on this picture \citep{2009ARA&A..47...63S}; 
the RSG progeniters found through direct observations of pre-SN images of nearby SNe IIP have the maximum ZAMS mass of $\sim 18M_\odot$, missing the massive RSGs beyond this limit while such massive RSGs have been observed in the Milky Way (MW). 
Several explanations have been proposed while no definitive conclusion has yet been reached; it might merely be an effect of observational bias \citep[e.g.,][]{2020MNRAS.493..468D}; RSGs exceeding $18 M_\odot$ may directly collapse into black holes without SN explosions 
\citep[e.g.,][]{2014MNRAS.445L..99H}; these massive RSGs might lose their envelope in their terminal evolution by some mechanism, resulting in SN types different from SNe IIP \citep[e.g.,][]{2010ApJ...717L..62Y}. 

Regarding the third possibility (i.e., the mass loss in the final phase), pulsational instability of RSGs has been suggested as a candidate for the mass ejection mechanism.
RSGs pulsate via the $\kappa$ mechanism, 
and pulsation in RSGs with a large luminosity-mass ratio ($L/M$) can lead to runaway growth in which the surface velocity may exceed the escape velocity, potentially leading to enhanced mass loss \citep{1997A&A...327..224H, 2010ApJ...717L..62Y}. 
Since (1) the $L/M$ ratio becomes larger toward the later stage of the stellar evolution and (2) more massive RSGs generally have a larger $L/M$ ratio, this mechanism, if followed by a mass loss, will selectively remove the hydrogen-rich envelope of massive RSGs above a certain threshold in the ZAMS mass, rapidly in the final evolution phase. This process may thus solve the RSG problem \citep{2025MNRAS.543.3929S}. 

This pulsation-driven mass loss may also explain another observationally inferred property of SN IIP progenitors; 
there are an increasing amount of observational data indicating that many SN progenitors experience extensive mass loss beyond the standard mass loss prescriptions.
In recent years, a phenomenon has been reported in which emission lines of highly-ionized gas (`flash feature') are detected in observations immediately after the explosion of canonical SNe II, which then disappear within a few days \citep{2017NatPh..13..510Y}. It has been reported for a significant proportion ($18\%$ or even $36\%$ ) of SNe IIP \citep{2016ApJ...818....3K, 2023ApJ...952..119B}. 
The flash feature indicates the existence of a dense CSM very close to its progenitor (`confined CSM'), likely formed by intensive mass ejection just before the explosion in the final few decades toward the SN\footnote{ 
We however note that the interpretation has not been established. For example, it has been suggested that the presence of a high-density bound envelope above the stellar photosphere may be sufficient to explain such observational characteristics, rather than introducing an extreme mass-loss process \citep{2024OJAp....7E..47F, 2025arXiv251014875M}.}; this matches the expected property of the late-stage RSG pulsation-driven mass-loss mechanism
In addition, SNe IIn and `interacting SNe' form an extreme variant of SNe associate with the extensive mass loss; they typically have denser and more extended CSM than the confined CSM, indicating more violent mass loss persisting for longer durations toward the SN \citep{2017hsn..book..403S}. 

The properties of RSG pulsation depend on the stellar structure. Therefore, at different metallicity, 
the stability of pulsation and the nature of pulsation-driven mass ejection may differ 
\citep{2025A&A...703A..61B, 2025MNRAS.543.3929S}. 
Indeed, the RSG problem has been raised by observations of SNe IIP in the local Universe, and there is an indication that it may be different or even nonexistent at low metallicity environments; SNe IIP with massive RSG progenitors ($17-25M_\odot$) have been reported at low-metallicity environment ($\sim 0.1Z_\odot$) \citep{2018NatAs...2..574A}. 
Therefore, studying the pulsational properties of RSGs at different metallicities may provide a powerful test as for whether the RSG pulsation is responsible for the RSG problem as well as the enhanced mass loss toward the end of the stellar demise. 


In this study, we investigate the effect of metallicity on the RSG pulsation stability, by performing dynamic calculations of RSGs at various metallicities.
This paper is organized as follows. 
In Section 2, an overview of the calculation method is provided. 
In Section 3, we present the calculation results, 
investigate the effect of metallicity on pulsation properties. There, we also propose new thresholds for pulsation stability that can cover a range of not only the stellar masses but also the metallicities, generalized to be applicable to various astronomical systems. 
In Section 4, we discuss implications of the present results for pulsation-driven mass loss processes as well as associated uncertainties, and suggest possible diagnostics through future observations. 
The paper is closed in Section 5 with conclusions. 
We further investigate effects of the treatment of convection in Appendix.

\section{Method}

\subsection{Computational framework}
In this study, 
we perform stellar evolution calculations of RSGs using MESA 
\citep{2011ApJS..192....3P, 2013ApJS..208....4P, 2015ApJS..220...15P, 2018ApJS..234...34P, 2019ApJS..243...10P}, version $24.08.1$.
The calculation settings largely follow those of \citet{2025MNRAS.543.3929S} (hereinafter SS25).
The calculations are performed for the ZAMS masses of 14, 16, 18, 20, and $22 M_\odot$, 
with metallicities of 0.1, 0.5, and $1.0 Z_\odot$. 

Standard stellar evolution calculations are performed up to the middle of the carbon burning stage. The calculations are then switched to dynamic calculations, by adopting an upper limit of $2.5 \times 10^{-3} \mathrm{yr}$ for the timestep.
This is significantly shorter than both the RSG's dynamical time and the Kelvin-Helmholtz time, 
allowing the calculation to resolve pulsations. 
The dynamical calculation is performed for 40,000 steps, 
with the maximum duration of $2.5 \times 10^{-3} \times 40,000 = 100\mathrm{yr}$ under stable conditions.
Within the range calculated in this study, the pulsation is found to grow on a timescale of a few tens of years and converge to one of the patterns described in Section 3.1. Thus, the adopted duration of 100 years is sufficient to classify the behavior of the pulsation growth.

The mass-loss properties in the 'pre-dynamical' phase is important. In the standard stellar evolution calculations up to the middle of the carbon burning stage, we adopt standard mass loss formulations (see Section 2.2).  In addition to these `standard' calculations, we also calculate a series of models with $Z=Z_\odot$ for which we artificially set the mass-loss rate zero for the following reason. Metallicity affects the RSG structure at the start of our dynamical calculations in two ways; 
changes in the envelope mass due to changes in the mass loss rate, and changes in the thermal structure due to changes in opacity. By adding the models with zero mass loss, we aim at differentiating these two possibilities as a main effect of the metallicity on the RSG pulsational properties. 

\subsection{Calculation settings up to the middle of carbon burning}
Following SS25, 
we perform standard evolutionary calculations up to the middle of the carbon burning stage, 
based on the MESA test suite of \texttt{20M\_pre\_ms\_to\_core\_collapse}. 
Some key input parameters/settings are the followings: 
\begin{itemize}
    \item The nuclear reaction network;  \\ \texttt{approx21\_cr60\_plus\_co56.net}.
    \item \texttt{tau\_factor}; set to 1.
    \item \texttt{delta\_mesh\_coefficient}; set to $0.5$ .
    \item \texttt{vflag}; set to \texttt{true}, using 
    a hydrodynamic solver with artificial viscosity.
    \item \texttt{Dutch} scheme is used for mass loss prescription.
    \item \texttt{TDC} (time-dependent convection); $\alpha_D = 1, \alpha_{P_t}=0$, and $\alpha_r = 0$, following \cite{2023ApJS..265...15J}.
\end{itemize}
The carbon abundance is recorded at the point where the central helium abundance falls below $10^{-4}$. 
Subsequent calculations are stopped when the carbon abundance becomes approximately half of this value, 
and the calculation switches to a dynamical calculation adopting the short timestep. 

Uncertainties associated with the treatment of convection are inherent in 1D stellar evolution calculations. The resulting convection-pulsation interaction can indeed be critical when considering the RSG pulsation \citep{1997A&A...327..224H}. This issue will be discussed in Section 4.2 and Appendix.


\subsection{Calculation settings for the dynamical calculations}
The parameter settings are essentially the same with those described in Section 2.2, except for the upper limit of the timestep set to $2.5 \times 10^{-3} \mathrm{yr}$. We note that this limit is 10 times larger than that adopted by SS25, but it is still significantly shorter than the characteristic timescale of the pulsation and thus sufficient to resolve individual pulsations; we confirmed that the results of SS25 can be reproduced with this setting.

Accordingly, when the pulsation takes place under stable conditions, no timescale shorter than this upper limit is involved, and thus the calculations essentially proceed using the timestep equal to the upper limit. 
In case instability occurs, this is signaled by an additional timescale shorter than this, and thus 
the calculations proceed with time steps much shorter than this upper limit. 
Even in such cases, we perform the calculation for 40,000 steps, resulting in the calculated evolution duration shorter than the nominal 100 yrs for the stable cases.

\section{Results}
\subsection{Pulsation patterns}
Examples of our dynamical calculations are shown in Figure 1. 
The pulsational properties can be classified into three cases as follows: 
\begin{itemize}
\item \textbf{limit cycle case:} The pulsation is steady at a constant amplitude, and the surface velocity does not exceed the escape velocity. This case is defined as the limit cycle case by SS25. 
\item \textbf{Runaway case:} The pulsation amplitude grows rapidly, and the maximum velocity reached in each pulsation cycle becomes comparable to the escape velocity. In most models in this category, the surface velocity exceeds the escape velocity at some point. In this runaway case (SS25), the calculation is terminated due to numerical instability. 
\item \textbf{Growth and damping case:} In this case, the surface velocity once exceeds the escape velocity, but then the pulsation amplitude is damped, without the calculation being terminated. The star repeats the same behavior until the end of the calculation, showing several such cycles. This case was not found by SS25, and is newly termed the growth and damping case in the present work.
\end{itemize} 

\begin{figure*}[ht!]
\centering
\includegraphics[width=\textwidth]{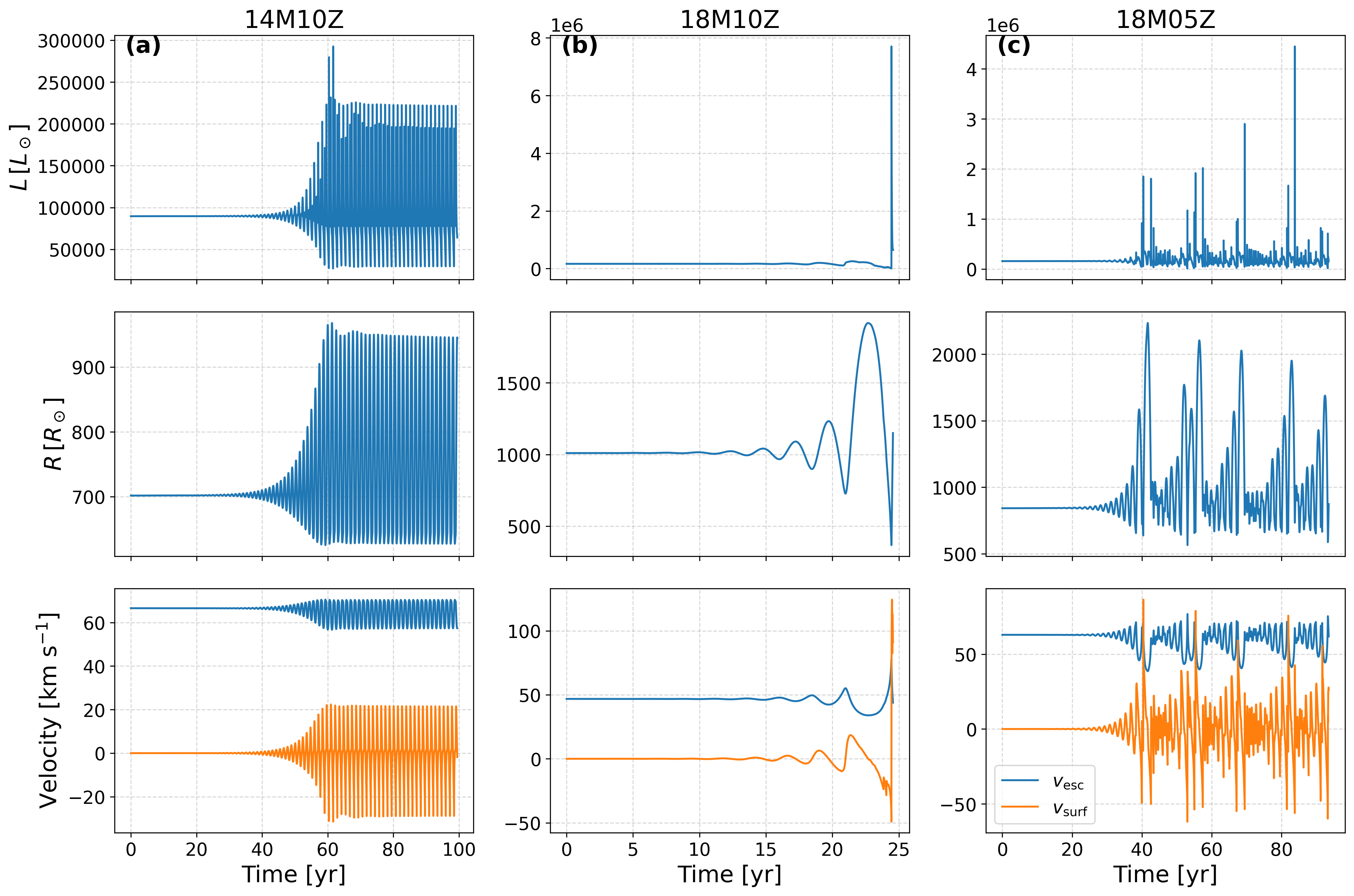}
\caption{Example of the dynamical evolution, for (a) the limit cycle case ($14M_\odot$, $1.0Z_\odot$), (b) the runaway case ($18M_\odot$, $1.0Z_\odot$), and (c) the growth and damping case ($18M_\odot$, $0.5Z_\odot$). The time evolutions of luminosity, radius, surface and escape velocities are plotted. }
\label{fig1}
\end{figure*}
Figure 1a shows an example of the limit cycle case.
After the initial growth in the pulsation amplitude, the model reaches a steady cycle with a constant amplitude. 
This is consistent with typical behaviors found by SS25.
While the surface velocity does not reach to the escape velocity (reaching about half of it), it indeed exceeds the local sound speed significantly.   
Therefore, while not modeled explicitly in the present work with MESA, this could potentially lead to some mass ejection following dissipation processes through shock waves. 

An example of the runaway case is shown in Figure 1b.
As the amplitude increases, the surface velocity reaches and exceeds the escape velocity. In other words, the pulsation is not stabilized before the surface velocity reaches the escape velocity. It is expected that the outermost envelope is not bound anymore, and that it will definitely (and directly) lead to mass ejection. MESA is not suitable to further evolve such a system and the calculation terminates. We note that the amplitude near the end of the calculation is comparable to the original stellar radius. The change in the luminosity is even more dramatic -- more than an order of magnitude as compared to the original luminosity. 
These results are consistent with SS25. 

Figure 1c shows an example of the growth and damping cycle case. Like the runaway case, the surface velocity continuously increases and reaches the escape velocity. 
However, in this case, this is followed by immediate damping of the amplitude, rather than termination of the calculation. 
The pulsation then returns to its growth phase. The star shows this growth and damping cycle repeatedly until the end of the calculation. 
This behavior was not reported in SS25, 
but a similar example was reported in \citet{2015A&A...573A..18M}, who investigated the pulsation properties of very massive stars. As is similar to the runaway case, we expect that the rapid expansion of the envelope is likely followed by an eruption of the outermost envelope.

\subsection{Effects of metallicity}
Hereafter, the models in which the surface velocity exceeds the escape velocity (the runaway case and the growth and damping case) are collectively called unstable cases; in these cases, an eruptive and dynamical, pulsation-driven mass ejection likely occurs following the rapid expansion of the envelope. The limit cycle case is called a stable case, in which the surface velocity never exceeds the escape velocity; 
we however note that it is still possible that an enhanced mass loss is triggered by the pulsation, since the pulsation indeed becomes supersonic.
\begin{figure*}[t]
\centering
\includegraphics[width=1.0\textwidth]{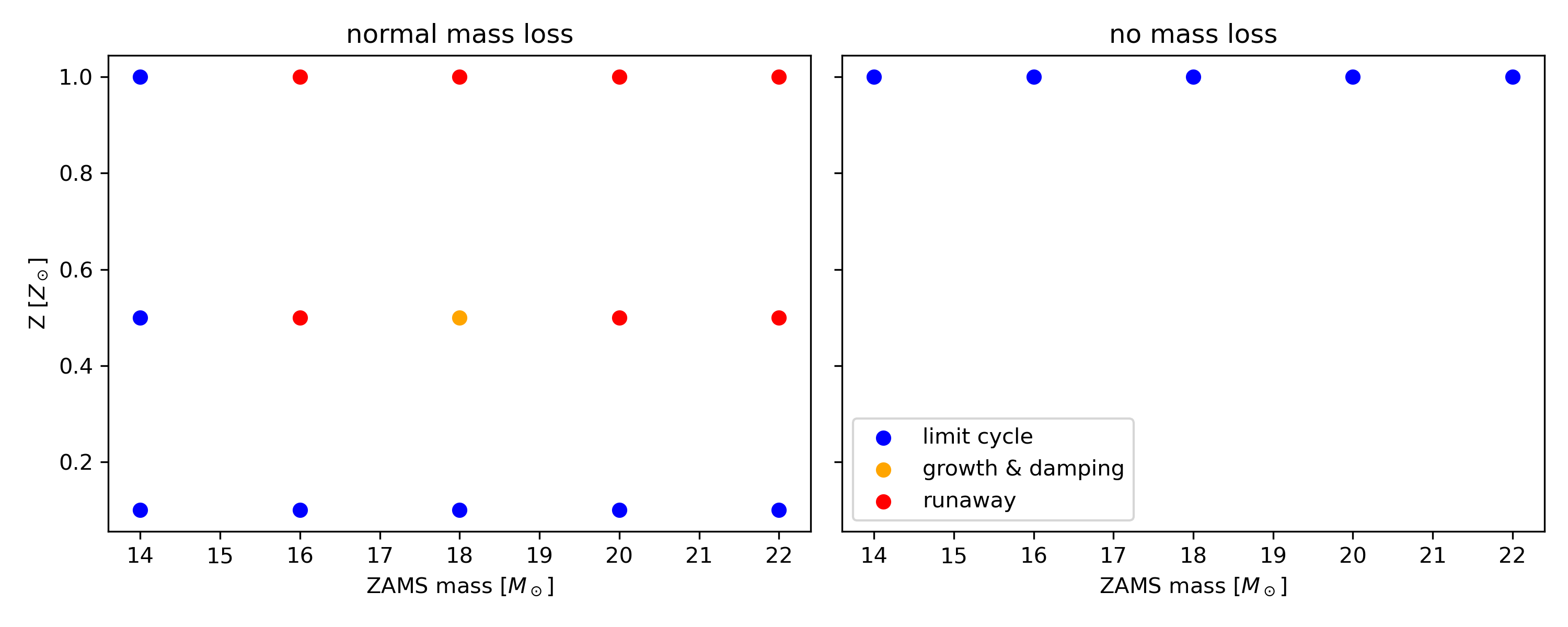}
\caption{Classification of the pulsation behavior in the $M_{\rm ZAMS}-Z$ plane. The left panel is for the models with the normal mass-loss prescription, while the right panel is for those without mass loss.}
\label{fig2}
\end{figure*}
Figure 2 (left panel) shows classification of the results in the ($M_{\rm ZAMS}, Z$) grids adopting the standard mass-loss prescriptions, following the criteria defined in Section 3.1. 
It is seen that the pulsation tends to stabilize in low-metallicity environments. In particular, 
for $0.1Z_\odot$, 
all the models result in the limit cycle case, demonstrating significant stabilization.

A question is if this stabilization at the low metallicity is driven by the metallicity-dependent mass loss before the late-time stage we examined here, or by the metallicity-dependent structure change (e.g., opacity). This is examined by checking the model sequence with $Z=Z_\odot$ but with the (pre-late stage) mass loss artificially switched off. As shown in Figure 2 (right panel), these models are stabilized against the pulsation. 
This means that the stabilization of pulsations in the low metallicity models is mainly due to the retention of envelope mass through the decrease of the mass-loss rate.

\begin{figure*}[ht!]
\centering
\includegraphics[width=\textwidth]{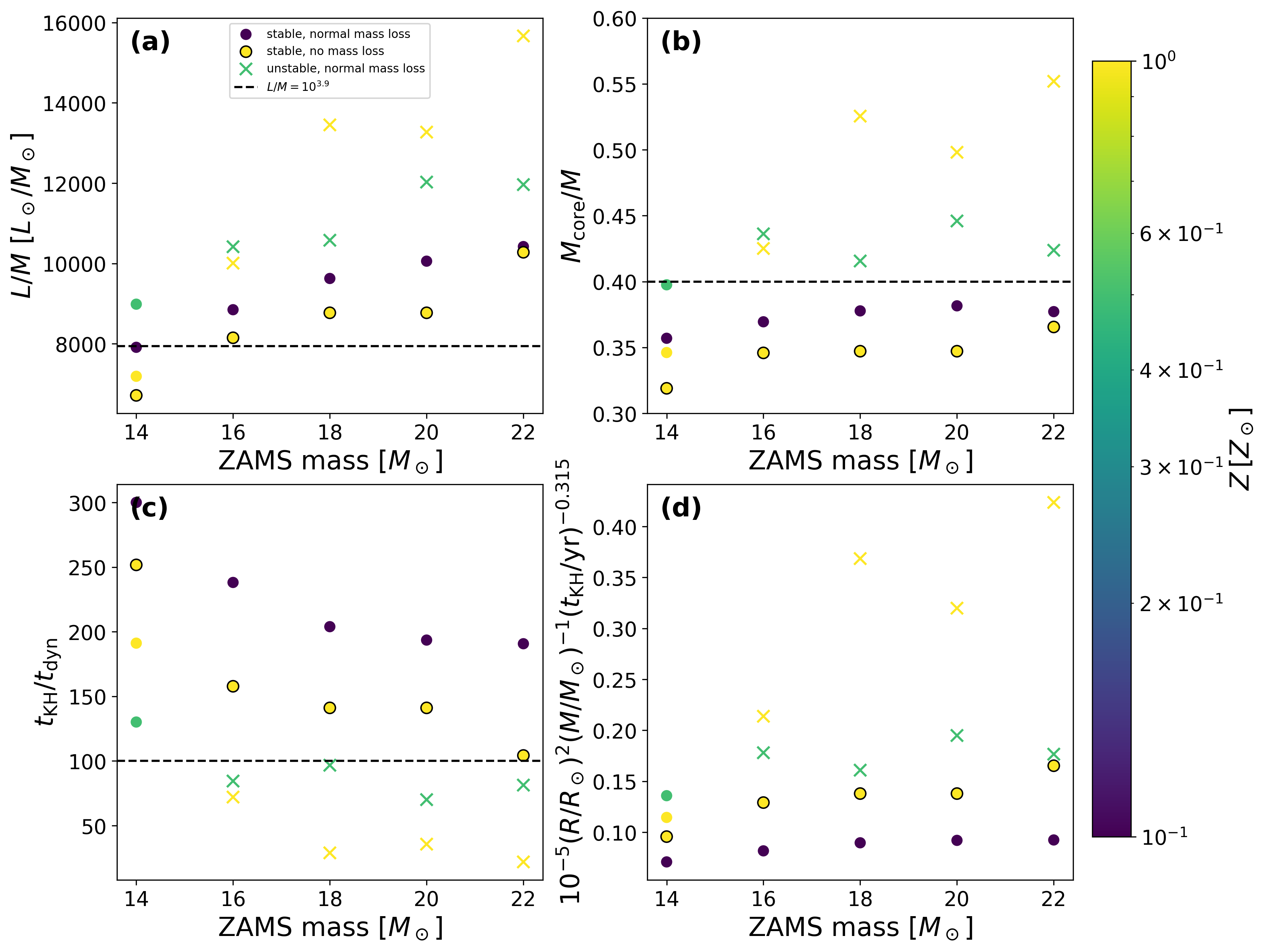}
\caption{A summary of the pulsational stability as compared to the proposed thresholds (on the vertical axis), with different models plotted as a function of the ZAMS mass (on the horizontal axis): (a) the luminosity-to-mass ratio $L/M$, (b) the core-to-total mass ratio $M_{\text{core}}/M_{\text{tot}}$, (c) the ratio of Kelvin-Helmholtz to dynamical timescale $t_{\text{KH}}/t_{\text{dyn}}$, and (d) the parameter proposed by \citet{2010ApJ...717L..62Y}. In all the panels, the color bar indicates the metallicity of the models. Yellow symbols ($1.0 \, Z_\odot$) with black borders represent the models calculated with the zero mass loss, whereas all the other symbols denote the models using the standard mass-loss prescription. The horizontal lines in panels (a), (b), and (c) indicate the proposed thresholds: $L/M = 10^{3.9} \, L_\odot/M_\odot$ (as shown in SS25), $M_{\text{core}}/M_{\text{tot}} = 0.4$, and $t_{\text{KH}}/t_{\text{dyn}} = 100$.}
\label{fig3}
\end{figure*}

\subsection{Thresholds for the pulsation instability}
Figure 3a shows the luminosity-mass ratio ($L/M$) of all the models computed here, showing whether each model is classified as the stable or unstable case. 
As suggested by SS25, the $L/M$ ratio provides at least a rough measure for the stability; especially, for the model sequence with $1.0Z_\odot$ incorporating the standard mass-loss prescriptions, the threshold $L/M = 10^{3.9}L_\odot/M_\odot$ (SS25) works well. 
However, it is seen that the critical value in $L/M$ is dependent on the metallicity; in other words, the $L/M$ ratio does not capture all the functions that affect the pulsation stability. While the relationship between $L/M$ and stability is useful as a qualitative picture, it is encouraged to construct a better criterion that works for a wide range of stellar evolution models. 

We especially point out one practical shortcoming of using the $L/M$ ratio; the $L/M$ ratio approaches a constant value toward higher mass, i.e., plateauing as a function of the mass, and a small change in the threshold value for $L/M$ will result in a large change in the critical mass that divides the stable and unstable cases. This will for example make it difficult to provide a quantitative prediction for the RSG problem.


\subsubsection{The core-total mass ratio}
In the mass range calculated in this study, 
luminosity can be approximated as a smoothly increasing function of the core mass, 
and this luminosity -- core mass relation is robustly established irrespective of details in the stellar-evolution parameters such as the mixing length \citep{2024A&A...682A.123T}. 
Therefore, 
the core-total mass ratio, $M_{\rm core}/M_{\rm tot}$, can be considered to show roughly the same trend as $L/M$. An advantage of introducing $M_{\rm core}/M_{\rm tot}$ is that 
it is a dimensionless quantity that may capture the main characteristics of the system under consideration. Also, the luminosity changes during the pulsation, while the change in the core mass is negligible -- this suggests that the core mass may be a more robust indicator of the global stability.

Figure 3b shows the core-total mass ratio at the start of the dynamical calculations, along with the pulsation stability. 
It can be seen that the core-total mass ratio of $\sim 0.4$ serves as the stability threshold across different metallicities. This quantity provides a clear picture regarding the pulsation stability of late stage RSGs, such that `RSGs with a small envelope mass are unstable against pulsation'.

\subsubsection{The timescale ratio}
Either of $L/M$ or $M_{\rm core}/M_{\rm tot}$ as the stability threshold rely on the underlying stellar evolution theory. We may want to extend this stability analysis to any (even non-stellar) systems, i.e., pulsation stability for overall hydrostatic systems, and thus generalize the prescription based on underlying physics of pulsation. 

The pulsation caused by the $\kappa$ mechanism is driven by competition of two physical processes -- dynamical motion (such as expansion and contraction of the outer envelope) and thermal energy exchange/transportation. 
The former occurs on the dynamical timescale, 
while the latter is characterized by the Kelvin-Helmholtz timescale of the outer layer. The ratio of the two, $t_{\mathrm{KH}}/t_{\mathrm{dyn}}$, 
can be interpreted as the `thermal responsiveness' of the outer envelope. 
Indeed, \citet{2025A&A...703A..61B} tracked the change of this quantity during the pulsation of RSGs, and concluded that runaway cooling may occur if/once this ratio becomes too small during pulsation, which may potentially lead to a mid-scale transient phenomenon. 

Here, we suggest that this quantity of the base-line hydrostatic models (i.e., the hydrostatic models used as inputs for the dynamical calculations) can be used as a global stability criterion.  
The timescale ratio ($t_{\mathrm{KH}}/t_{\mathrm{dyn}}$) compares the strengths of the thermal response and the dynamical response. 
A larger ratio means that the dynamical response occurs more frequently during each thermal response, 
thus smoothing out the thermal response. In other words,
this quantity can be considered an indicator of whether the system will stabilize, not just thermal responsiveness.

Figure 3c shows the ratio of $t_{\mathrm{KH}} = GM_{\rm tot}M_{\rm env}/RL$ to $t_{\mathrm{dyn}}=\sqrt{R^3/GM_{\rm tot}}$ along with pulsation stability, where $M_{\rm env}$ denotes the envelope mass. 
It can be seen that there is a threshold of approximately $t_{\mathrm{KH}}/t_{\mathrm{dyn}} = 100$ that can apply across different metallicities. 
We note that the (unstable) model with $18M_\odot$ and $0.5Z_\odot$, that is just around this threshold, is indeed classified as the growth and damping case, representing the boundary between stability and instability; this adds further justification for the threshold adopted here. 

The timescale ratio is expected to apply to test the pulsation stability of overall hydrostatic systems, not limited to RSGs. 
In recent years, pulsations and runaway phenomena due to the $\kappa$ mechanism have been reported for various stars/systems, such as supermassive stars \citep{2015A&A...573A..18M}, common envelopes \citep{2017MNRAS.470.1788C}, Thorne-\.{Z}ytkov objects \citep{2023MNRAS.524.1692F}, quasi-stars \citep{2026ApJ..1000L...4C}, and TP-AGB stars \citep{2026A&A...707A.342C}. 
The present argument indicates that the timescale ratio as suggested here may provide a unified way to discuss/understand these pulsations of various objects.

\section{Discussion}

\subsection{Pulsation-driven mass ejection}

Pulsation may lead to an enhanced mass loss. In the unstable case, the surface velocity exceeds the escape velocity indicating that the outermost layer becomes unbound, and then an eruptive mass loss would naturally occur. Even in the stable case, the surface velocity can exceed a local sound speed, and then a mass loss may likely be induced by energy dissipation by shock waves. 
As discussed in Section 3.2, for given ZAMS mass, the envelope mass is a key quantity that characterizes the pulsation stability. If a pulsation-driven mass loss is important, its effect on changing the envelope mass will further affect the stability -- therefore the stability and possible mass loss are mutually coupled in an interactive way. Formulating the pulsation-driven mass loss mechanism is thus necessary to understand the final amount of the mass loss and the pulsation instability of the RSGs.

In the runaway case, an eruptive mass loss is expected. If this would happen, the mass loss will not only eject mass but also carry away energy, and thus it may operate as a damping process of the pulsations. 
Indeed, an idea of how a damping process would affect the stability can be seen in the growth and damping case, while this damping is not due to the additional/eruptive mass loss (which is not currently taken into account in our calculations with MESA) -- the damping reduces the pulsation amplitude and stabilizes the system. The limit cycle case would not directly lead to an eruptive mass loss, but it may also lead to mass loss through energy dissipation; this in turn will reduce the amplitude and surface velocity, and thus the mass-loss rate would be decreased as the pulsation is damped. 

The above arguments indicate that the pulsation growth and damping are coupled. In (some of) the unstable cases, this may lead to stabilization. Once the system is stabilized (including the limit cycle case), the final mass loss may be determined by the balance between the pulsation growth and damping. 

Since such mass loss processes are not treated in the present MESA's mass loss schemes, 
further study is needed to directly link the mass loss processes to the dynamic calculations resolving pulsation cycles. For example, as an initial attempt, 
\citet{2015A&A...573A..18M} introduced a scheme to link the growth rate of pulsations with the mass-loss rate. 
By introducing dissipation parameters, 
they extracted a portion of the energy gain during the pulsation, computed the mass-loss rate on the energetic ground, and dealt with the stabilization of pulsations associated with the mass loss.

Furthermore, in order to develop consistent stellar evolution calculations up to core collapse including the pulsation-driven mass loss, 
it is also important to estimate the mass-loss rate solely based on the global physical quantities of the star that can be obtained from hydrostatic calculations. 
For example, 
\citet{2010ApJ...717L..62Y} (hereinafter YC10) treated the pulsation-driven mass loss phenomenologically, assuming that the mass-loss rate is connected to the pulsation growth rate that is extracted by a linear analysis of the pulsation stability on the stellar structure obtained by hydrostatic (canonical) stellar evolution calculations; 
$\dot{M} = \eta^\alpha \dot{M}_{\mathrm{JNH88}}$, where $\eta$ is the pulsation growth rate and $\dot{M}_{\mathrm{JNH88}}$ is the standard mass-loss rate widely used in the stellar evolution calculations.  They further showed that $\eta$ can be well fitted as 
\[
\log \eta = C_1 (R/R_\odot)^2(M/M_\odot)^{-1}(t_{KH}/\mathrm{yr})^{-0.315} - C_2 \ ,
\]
using the global quantities obtained through hydrostatic simulations.

We may obtain a further insight by comparing this phenomenological and global mass-loss prescription with the results of our stability analysis based on dynamical calculations. 
Figure 3d shows how the YC10's mass-loss parameter, $10^{-5}(R/R_\odot)^2(M/M_\odot)^{-1}(t_{\mathrm{KH}}/\mathrm{yr})^{-0.315}$, is related to the RSG's pulsation stability. 
In fact, we find that this quantity also functions well as a stability threshold, and exhibits a similar behavior to that expected from the other thresholds discussed in this paper. 
This means that those determined to be unstable in this study (and in SS25) will also exhibit an enhanced mass loss according to the YC10's formulation. Therefore, 
the formulation of the pulsation-driven mass-loss rate introduced in YC10 is qualitatively consistent with the present study, and this formulation may be adopted as a baseline prescription for the pulsation-driven mass loss. We note that further developing and calibrating the `global' mass-loss rate prescription requires the dynamical calculation self-consistently including the mass loss (see above). 

\subsection{Uncertainties in the present calculations, and future observational predictions}
As discussed in Section 3.2, the envelope mass is one of the key quantities that characterize the pulsation stability. However, the mass loss prescriptions used in the standard stellar evolution models have significant uncertainties 
\citep{2014ARA&A..52..487S}. 
Accordingly, theoretically predicting pulsation stability  for stars with non-negligible envelope stripping (before the late stage at which the stability is examined) involves significant uncertainties, e.g., for $Z \sim Z_\odot$. On the other hand, as long as the picture of having a higher mass-loss rate at higher $Z$ is correct, our conclusions on the effect of the metallicity on the pulsation stability should be qualitatively correct. Especially, since line and dust-driven mass losses are considered to be minimal at low-metallicity environments, 
the argument of favoring the stabilization toward lower $Z$ can be regarded as a robust prediction. 


This prediction is qualitatively consistent with the RSG problem. It is based on the investigation of SN IIP progenitors in the local universe (at $\sim Z_\odot$), and we showed that the high-mass RSGs are pulsationally unstable and may introduce a pulsation-driven mass loss (see also SS25)\footnote{We note that the current critical mass dividing the stable and unstable cases is $M_{\rm ZAMS} \sim 15 M_\odot$, which is significantly lower than the high-mass end of the RSG progenitors for SNe IIP ($\sim 18 M_\odot$). We however note that the stability limit may change once the pulsation-driven mass loss is coupled with the stability analysis (Section 4.1). Also, the treatment of convection and resulting convection-pulsation coupling may shift the stability threshold (see below).}. 

This scenario provides an interesting prediction; 
if the RSG problem is explained by the pulsation-driven mass loss, then the RSG problem does not exist or has a different threshold in low-metallicity environments. Specifically, the scenario predicts that a certain number of SNe IIP originating from RSG progenitors exceeding $20 M_\odot$ should exist. 
In fact, there are accumulating evidences that some SNe IIP at low-metallicity environments have the RSG progenitors exceeding the `local-Universe' RSG problem threshold, including SN 2015bs \citep[$M_{\rm ZAMS} \sim 20 M_\odot$ and $Z \sim 0.1 Z_\odot$;][]{2018NatAs...2..574A}. 

This scenario can be further tested by future surveys such as Rubin/LSST, Roman, JWST that penetrate toward high redshift and/or lower metallicity environments; they 
should reveal many SNe originating from massive RSGs in low-metallicity environments. 
Furthermore, if the pulsation-driven mass ejection is linked to the confined CSM around SN II progenitors, a fraction of SNe II showing the confined CSM may be decreased toward higher redshift / lower metallicity. Similarly, if such a mass loss is associated with (some of) SN IIn progenitors, SNe IIn may be less common in 
lower-metallicity environments. 

As described in Section 3.3.1, RSGs with a low-mass envelope are unstable against pulsations. 
If an RSG loses its envelope by the pulsation-induced mass ejection, it becomes progressively more and more unstable to pulsations. 
Therefore, once the pulsation-induced mass ejection starts to operate and it dominates the mass-loss rate, the RSG is expected to rapidly lose its envelope. If the pulsation-driven mass loss is strong enough (so as to explain the RSG problem), then the mass ejection may continue until the full removal of the hydrogen-rich envelope, so that the subsequent SN is not of type II anymore \citep{2010ApJ...717L..62Y}. 

\begin{figure}[ht!]
\centering
\includegraphics[width=\columnwidth]{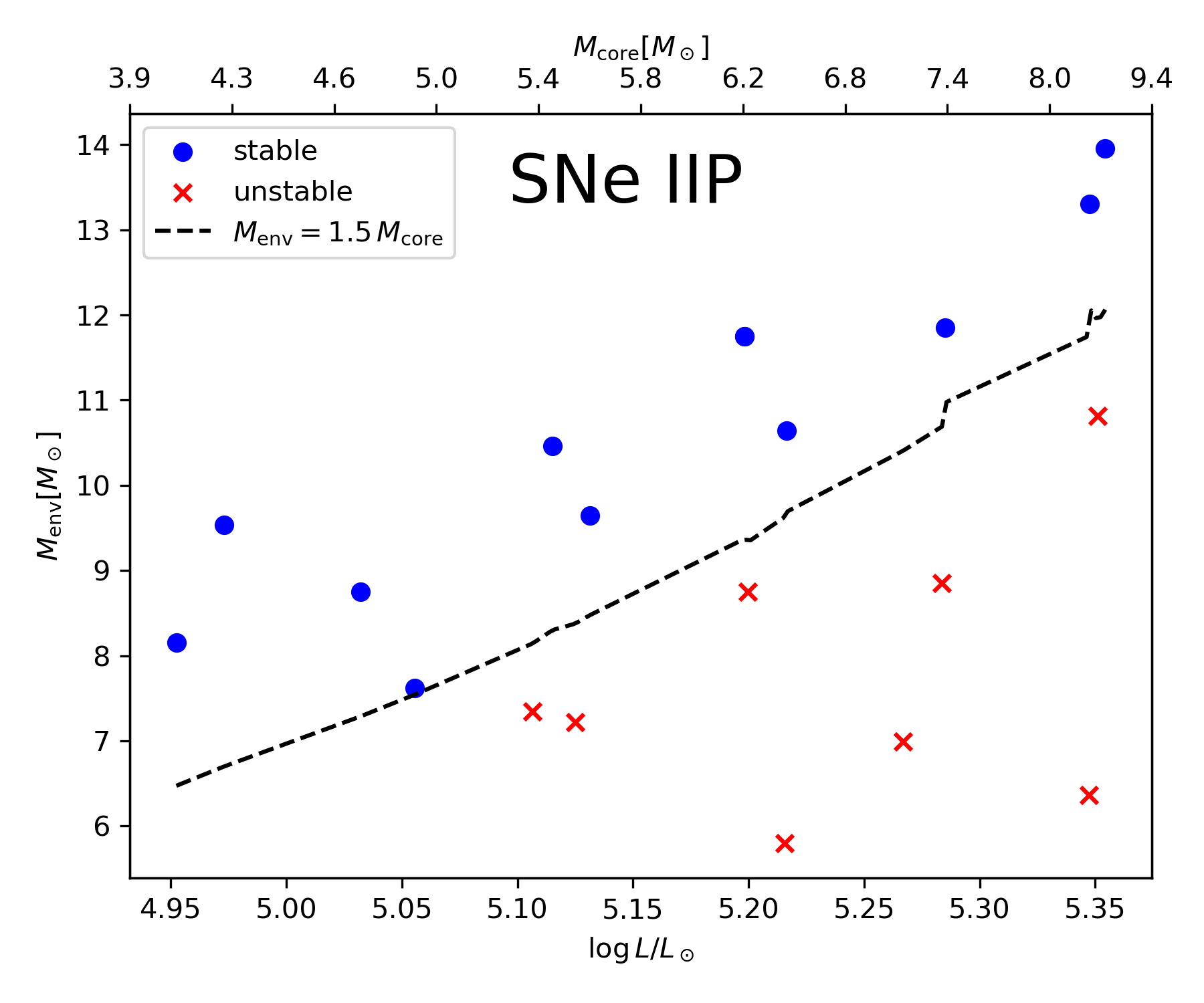}
\caption{The pulsation stability in the $\log L$–$M_{\text{env}}$ plane. $M_{\mathrm{core}}$ converted from $\log L$ is shown on the upper horizontal axis. 
The stability threshold, based on $M_{\mathrm{env}} = 1.5M_{\mathrm{core}}$ (i.e., $M_{\mathrm{core}}/M_{\mathrm{tot}} = 0.4$; Section 3.3.1), is shown by the dashed line.}
\label{fig4}
\end{figure}

The above argument leads to an interesting prediction; for given ZAMS mass, we expect to have the lower limit for the envelope mass to explode as SNe IIP, and this limit is higher for more massive progenitors. 
Figure 4 shows the luminosity ($\log{L}$) and the envelope mass ($M_{\mathrm{env}}$) at the start of the dynamic calculations, separated into the stable and unstable cases. 
Using the relation between $L$ and $M_{\rm core}$, 
$L$ can be converted to $M_{\rm core}$ which is shown on the upper horizontal axis. Figure 4 indicates that for $M_{\rm core} \sim 4.5 M_\odot$ ($M_{\rm ZAMS} \sim 14 M_\odot$ ), we expect that all SNe IIP have $M_{\rm env} > 7 M_\odot$ (no SNe IIP with $M_{\rm env} < 7 M_\odot$); for $M_{\rm core} \sim 7.5 M_\odot$ ($M_{\rm ZAMS} \sim 20 M_\odot$ ), we expect that all SNe IIP have $M_{\rm env} > 11 M_\odot$ (no SNe IIP with $M_{\rm env} < 11 M_\odot$), and so on. 
While quantitative prediction requires further study (see Section 4.1), this behavior provides an interesting possibility for an observational test; essentially the same figure can also be created from observational results, e.g., by analyzing nebula spectra and plateau-phase light curves \citep{2025ApJ...990...60F}.

It is also important to note that the dynamic calculation of large-amplitude pulsations in MESA contains uncertainties in its physical treatment. 
\citep{2025arXiv251014875M} performed a 3D hydrodynamic simulation of an RSG envelope for $M_{\rm ZAMS} = 20M_\odot$, and showed that the pulsations result in asymmetric, large-scale CSM; non-radial modes are not directly treated in MESA. 
MESA is also limited in treatment of shock waves, e.g., adopting artificial viscosity, that should be important in large-amplitude pulsations where the velocity greatly exceeds the sound speed. Ultimately, comprehensive understanding of the late-stage RSG pulsation and its relation to an enhanced mass loss thus requires intensive multi-dimensional hydrodynamics simulations including multiple physical processes, but an analysis presented here provides a useful base-line model that can be tested by observations. 

Additionally, the treatment of convection is an inherent issue in one-dimensional stellar evolution codes, for which we have adopted the default parameter set in the TDC framework in MESA. However, neither the quantitative assessment of resulting uncertainties nor the calibration of convection parameters has been performed for the RSG pulsation. To address this issue, we have performed additional MESA simulations by varying the TDC parameters in MESA, following the approach of \citet{2026ApJ..1002..172F}. The details of this exercise are presented in Appendix. There, we find that the important TDC parameters that can affect the RSG pulsation stability are $\alpha_D$ (turbulent viscous dumping parameter) and $\alpha_M$ (eddy viscous dissipation parameter); for a given stellar model, changing these parameters can result in the change in the pulsation amplitude and the stability. 
The most influential factor is the choice of $\alpha_M$, which is set to 0 in our default calculations.
Changing $\alpha_M$ will involve a shift in the threshold for pulsation instability (e.g., the ZAMS mass threshold above which a star becomes pulsationally unstable at solar metallicity).
As discussed in Appendix, in case of $\alpha_M=0.25$ (as adopted for Cepheids in Farag et al. 2026), we find that the calculation terminates likely due to the nonlinearity introduced by the dissipative term.  Estimating the stability limit thus involves uncertainty, but the following properties can be observed based on the pulsation growth rate for $\alpha_M=0.25$; the $14M_\odot$ model experiences limit cycles and the $18M_\odot$ model experiences runaway cycles. Considering that the threshold is $\sim 15M_\odot$ for $\alpha_M = 0$, the threshold shift by changing $\alpha_M=0$ to $0.25$ is estimated to be at most a few $M_\odot$. Therefore, the threshold mass and metallicity for the RSG pulsation stability will be affected by the treatment of the convection, which remains as a key uncertainty in the present work. However, 
We expect that the key conclusions in the present work, such that the RSGs become more unstable toward the higher mass and that the low-metallicity stabilize the RSG pulsation, remain unchanged (see Appendix for further details). 

One direction to fix this issue is to calibrate the models/schemes with observations of pulsational properties of RSGs in the MW and SN IIP progenitors in nearby galaxies. This also applies to estimate the uncertainty involved in the treatment of the pulsation-driven mass loss. In the models used in this study, even the limit cycle case with a relatively low ZAMS mass exhibits luminosity variations of approximately a factor of three. Although a direct comparison with the light curves of pulsating RSGs is not straightforward due to various factors such as dust formation/obscuration and the non-monotonic nature of the pulsations, this level in the luminosity variation is apparently too large as compared to the observed properties of RSGs \citep{2018ApJ...859...73S}. Alternatively, these schemes need to be calibrated with the observed RSGs especially in the late stage -- such a sample is expected to be substantially increased with the Rubin/LSST whose horizon can extend beyond the MW and may routinely recover SN IIP progenitors in nearby galaxies.

Furthermore, a rapid increase in luminosity in the runaway case of this study has either not been observed or appears to be extremely rare in observed RSGs. One important issue is that the associated timescale in this phase may be very short and difficult to identify in RSG samples, if the mass loss could quickly remove the envelope in such a case. 
Alternatively, the associated eruptive mass loss may be observed as transient phenomena -- again, such transients may be identified in the Rubin/LSST era. In addition, depending on the timing of the mass loss and the SN explosion, the search for the related pre-SN outburst in SN progenitors (including non-SN IIP types) is an important direction that can provide calibration of the RSG pulsation and possible pulsation-driven mass loss. 
The analysis presented here provides a useful base-line model that can be tested by future observations.

\section{Conclusions}
In this study, we studied the pulsation stability of massive RSGs at various metallicities.
Specifically, for stars with $Z = 0.1$, $0.5$, and $1.0 Z_\odot$ and $M_{\rm ZAMS} = 14$, $16$, $18$, $20$, and $22M_\odot$, we performed hydrodynamic calculations using MESA, starting at the middle stage of carbon burning. We adopted the timestep sufficiently small so that the pulsations are resolved. 

Our results are summarized as follows: 
\begin{itemize}
    \item The RSG pulsation is stabilized at low-metallicity environment. 
    In particular, 
    at $Z = 0.1Z_\sun$, 
    all the RSGs investigated here ($M_{\rm ZAMS} = 14 - 22 M_\odot$) are stabilized. 
    \item The main reason for the stabilization of the RSG pulsation at low metallicity is the reduction in the mass-loss rate before the middle of the carbon burning, which allows the envelope to be retained.
    \item The luminosity-mass ratio ($L/M$), 
    which has been suggested as a standard threshold for the pulsation stability, does not fully capture the metallicity dependence.
    \item This motivates us to investigate possible alternative and generalized thresholds for the pulsation stability; the core-total mass ratio and the thermal-dynamical timescale ratio. 
    The core-total mass ratio also allow an intuitive understanding of the pulsation stability of the RSG. Furthermore, the thermal-dynamical timescale ratio can be applied to various hydrostatic objects beyond its application to RSGs. 
\end{itemize}
Based on the above results, we made the following suggestions regarding the possibility of pulsation-driven mass ejection and its observational verification.
\begin{itemize}
    \item {\bf RSG problem: }
    If the RSG problem is to be explained by the pulsation instability and related mass loss, 
    then the RSG problem does not exist in low metallicity environments, or the threshold may be different. This is testable by surveys of SNe IIP either at high redshift (e.g., Roman), and/or at low-metallicity environments in the local Universe (e.g., LSST) complemented with pre-SN progenitor searches (e.g., JWST). 
    \item {\bf pre-SN mass loss: } If the pulsation-induced mass ejection is responsible for the extensive pre-SN mass ejection for SNe II and IIn, then the frequency of 'flash features' and the observation frequency of Type IIn supernovae are expected to decrease at low metallicity environments and at high redshift (again testable by the above-mentioned observational facilities).
    \item {\bf SN IIP progenitor distribution: } We predicted that there is a lower limit for the envelope mass to explode as SNe IIP, and this limit is higher for more massive progenitors. Based on this, we roughly predicted the distribution of SN progenitors in the $\log L-M_{\rm{env}}$ plane, in the scenario in which the pulsation-driven mass loss shapes the fate of RSGs. This is testable by present and future samples of SN IIP observational data. 
\end{itemize}

While the present work, as well as those in the literature, highlight that the RSG pulsation especially toward the end of their lives can potentially alter our pictures on massive star evolution and SN progenitors, there are many uncertainties that should be addressed in the future, such as the treatment of convection, effect of multi-dimensional motion, pulsation-driven mass-loss mechanism and its coupling to the pulsational properties, and so on. In the coming decade with increasing samples of observed RSGs, SN progenitors and related transients, further sophisticating the models and calibrating them with the related observations will be an important direction, and the present study provides a useful base-line model.

\begin{acknowledgments}
The authors thank Koh Takahashi and Qiliang Fang for stimulating discussion. KM acknowledges support from JSPS KAKENHI grant No. JP24KK0070, JP24H01810, JP24K00682, and JP23H04894.
The MESA inlists and associated files used in this work are available on Zenode at \dataset[doi:10.5281/zenodo.25518976
]{}
\end{acknowledgments}
\appendix

\section{Treatment of convection and its effect on the RSG pulsation}
\subsection{Calculation setups}
In this Appendix, we investigate the effect of the convection prescription on the RSG pulsation and associated uncertainties by adjusting the TDC parameters in MESA. We use the $14M_\odot$ and $18M_\odot$ models with the standard (pre late-stage) mass-loss prescription. In addition, we also test the $18M_\odot$ model in which the pre-evolutionary mass-loss rate is (artifically) set to zero. The calculation settings are summarized in Table 1.
\begin{table*}[h]
\caption{}
\label{tab:example}
\begin{tabular*}{\textwidth}{@{\extracolsep{\fill}}ccccccc}
\hline
ZAMS mass & model name & $\texttt{Dutch\_scaling\_factor}$ & $\alpha_D$ & $\alpha_{P_t}$ & $\alpha_R$ & $\alpha_M$ \\
\hline
$14M_\odot$ & default & 1.0 & 1.0 & 0 &0 & 0\\
$14M_\odot$ & $\alpha_D=0.5$ & 1.0 & 0.5 & 0 & 0 & 0 \\
$14M_\odot$ & $\alpha_D=2.0$ & 1.0 &2.0 & 0 & 0 & 0 \\
$14M_\odot$ & $\alpha_{P_t}=1.0$ & 1.0 &1.0 & 1.0 & 0 & 0 \\
$14M_\odot$ & $\alpha_R=0.5$ & 1.0 & 1.0 & 0 & 0.5 & 0 \\
$14M_\odot$ & $\alpha_R=1.0$ & 1.0 & 1.0 & 0 & 1.0 & 0 \\
$14M_\odot$ & $\alpha_M=0.25$ &1.0 & 1.0 & 0 & 0 & 0.25 \\
$14M_\odot$ & $\alpha_M=1.0$ & 1.0 & 1.0 & 0 & 0 & 1.0 \\
$18M_\odot$ & default & 1.0 & 1.0 & 0 &0 & 0\\
$18M_\odot$ & $\alpha_D=0.5$ & 1.0 & 0.5 & 0 & 0 & 0 \\
$18M_\odot$ & $\alpha_D=2.0$ & 1.0 & 2.0 & 0 & 0 & 0 \\
$18M_\odot$ & $\alpha_{P_t}=1.0$ & 1.0 & 1.0 & 1.0 & 0 & 0 \\
$18M_\odot$ & $\alpha_R=0.5$ & 1.0 & 1.0 & 0 & 0.5 & 0 \\
$18M_\odot$ & $\alpha_R=1.0$ & 1.0 & 1.0 & 0 & 1.0 & 0 \\
$18M_\odot$ & $\alpha_M=0.25$ & 1.0 & 1.0 & 0 & 0 & 0.25 \\
$18M_\odot$ & $\alpha_M=1.0$ & 1.0 & 1.0 & 0 & 0 & 1.0 \\
$18M_\odot$ & default no mass loss& 0.0 & 1.0 & 0 &0 & 0\\
$18M_\odot$ & $\alpha_D=0.5$ no mass loss & 0.0 & 0.5 & 0 & 0 & 0 \\
$18M_\odot$ & $\alpha_D=2.0$ no mass loss& 0.0 & 2.0 & 0 & 0 & 0 \\
$18M_\odot$ & $\alpha_{P_t}=1.0$ no mass loss& 0.0 & 1.0 & 1.0 & 0 & 0 \\
$18M_\odot$ & $\alpha_R=0.5$ no mass loss& 0.0 & 1.0 & 0 & 0.5 & 0 \\
$18M_\odot$ & $\alpha_R=1.0$ no mass loss& 0.0 & 1.0 & 0 & 1.0 & 0 \\
$18M_\odot$ & $\alpha_M=0.25$ no mass loss& 0.0 & 1.0 & 0 & 0 & 0.25 \\
$18M_\odot$ & $\alpha_M=1.0$ no mass loss& 0.0 & 1.0 & 0 & 0 & 1.0 \\
\hline
\end{tabular*}
\end{table*}

\begin{figure}[ht!]
\centering
\includegraphics[width=\columnwidth]{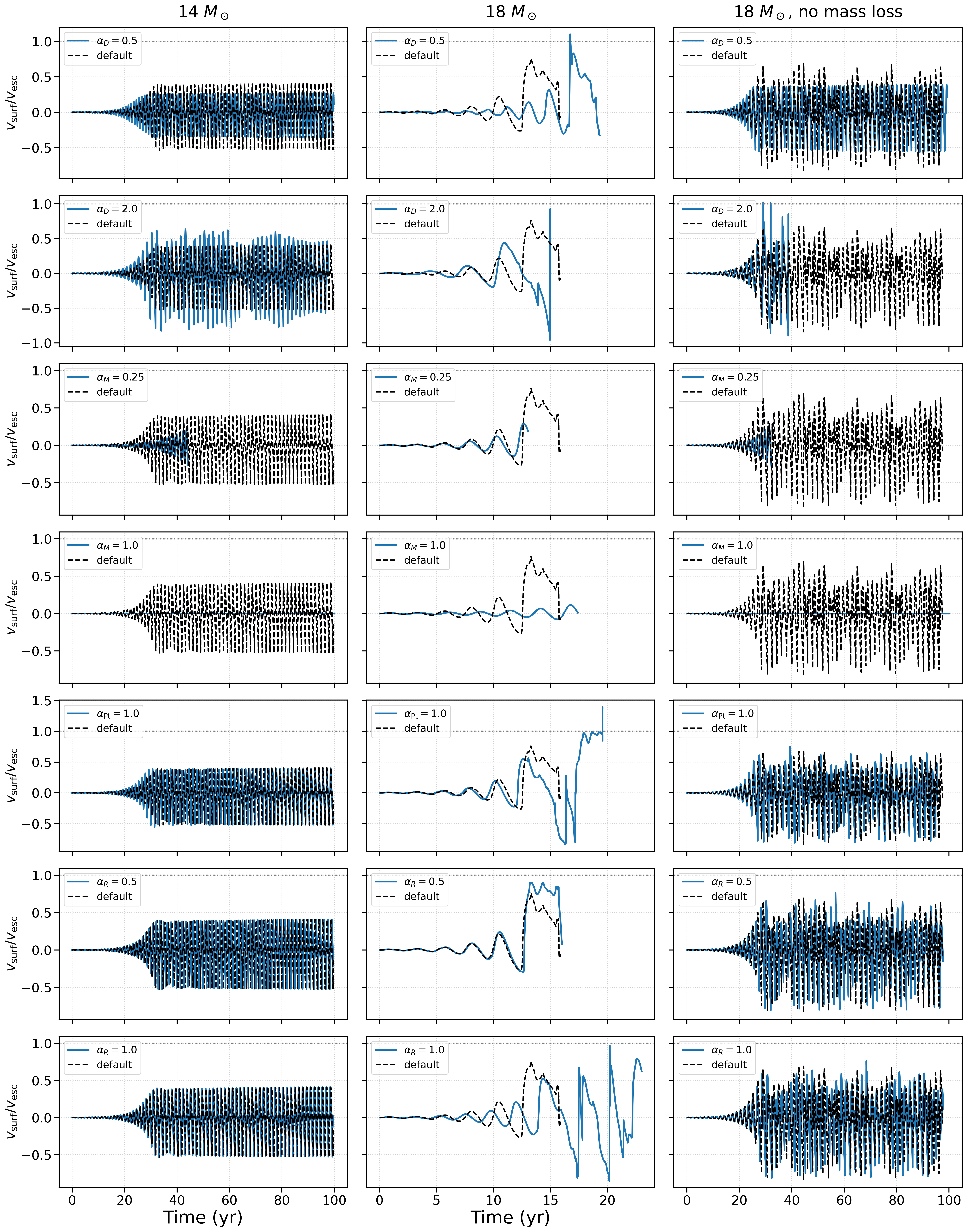}
\caption{Time evolution of $v_{surf}/v_{esc}$ in the pulsation calculations, with different sets of the TDC parameters. For comparison, the case where default parameters are used is plotted by a dashed line.}
\label{fig5}
\end{figure}

For each model, the TDC parameters are set unchanged through the entire evolution from the ZAMS stage, to avoid inconsistency between the TDC parameters in the base-line models and the dynamical calculations. While the resulting variations in luminosity and radius are negligible and unlikely to affect the pulsation stability, the pulsation period may be affected by different TDC parameters.

\subsection{Results and discussion}
Figure 5 shows the time evolution of $v_{\text{surf}}/v_{\text{esc}}$ for each model. In the models calculated here, we find that changes in $\alpha_R,$ and $ \alpha_{P_t}$ do not affect the final pulsation stability. In some models where $\alpha_M$ and $\alpha_D$ are changed, the final pulsation stability is different.
Generally, increasing $\alpha_M$ or decreasing $\alpha_D$ suppresses the growth of pulsations, as summarized below. 

$\alpha_D$ is the turbulent viscous damping parameter which determines the saturation of TDC, and increasing $\alpha_D$ results in decreasing convection speeds. While a simple interpretation is difficult, as $\alpha_D$ is increased, 
the interaction between convection and pulsation acts to increase the pulsation amplitude. Indeed, in certain models which are originally classified as the limit cycle case, $v_{\text{surf}}/v_{\text{esc}}$ exceeds 1 once $\alpha_D$ is set 2.0 (larger than the default value), changing the pulsational stability threshold. However, the general dependence is unchanged -- the $14M_\odot$ models and the $18M_\odot$ models (with the standard mass-loss prescription) are classified as the limit cycle case and runaway case, respectively, irrespective of the value of $\alpha_D$.

$\alpha_M$ is the prefactor on the term accounting for the eddy viscous dissipation. It is inferred that the eddy-viscosity dissipation extracts energy from the pulsations, thereby inhibiting their growth. In the models accounting for the eddy viscosity via the $\alpha_M$ parameter, pulsation growth is strongly suppressed; notably, in the models with $\alpha_M = 1.0$, the pulsations showed almost no growth over a period of 100 years. 
The calculations with $\alpha_M = 0.25$ tend to be halted due to numerical issues during the pulsation growth phase, but these models also indicate the suppression of the pulsation. 
The results suggest that accounting for the eddy viscosity could potentially alter even the stability of the pulsations. 

As described above, the selection of TDC parameters can change the threshold for pulsation instability (e.g., in the ZAMS mass for given metallicity). The parameter that has the biggest impact on the results among those investigated here is $\alpha_M$. Based on the amplitude growth rate, we estimate that the $14M_\odot$ model results in a limit cycle and the $18M_\odot$ model in runaway for $\alpha_M=0.25$. Comparing these results to the threshold of $\sim 15M_\odot$ for $\alpha_M=0$, we conclude that the threshold shift will be at most a few $M_\odot$ (Note that $\alpha_M=0.25$ is the value used for Cepheids in \cite{2026ApJ..1002..172F}).

While these factors could influence the results of the present study, the key properties such as the initial growth rate of pulsations still exhibit a strong dependence on the ZAMS mass and envelope mass, if the same $\alpha_M, \alpha_D$ are adopted for different ZAMS masses. Therefore, although the choice of convection parameters might lead to systematic shifts in threshold values, we conclude that the main finding of this study remains unchanged.

\bibliography{bib}

\end{document}